\documentclass[aps,prl,twocolumn,superscriptaddress,10pt,footinbib,nobibnotes,altaffilsymbol]{revtex4-2}

\usepackage{graphicx}
\usepackage{amssymb, amsmath}
\usepackage[utf8]{inputenc}
\usepackage[T1]{fontenc}
\usepackage{enumerate}
\usepackage{hyperref}
\usepackage{braket}
\usepackage{amsmath}
\usepackage{mathdots}
\usepackage{orcidlink}
\usepackage[normalem]{ulem}

\makeatletter
\let\oldfnsymbol\@fnsymbol
\renewcommand{\@fnsymbol}[1]{%
    \ifnum#1=1\relax
        \ensuremath{\dagger}%
    \else
        \oldfnsymbol{#1}%
    \fi}
\makeatother

\newcommand{\bonnpi}{Physikalisches Institut, Universität Bonn, Nussallee 12, 53115 Bonn, Germany}
\newcommand{\Salernodf}{Dipartimento di Fisica ‘‘E.R. Caianiello’’, Università degli Studi di Salerno and INFN, Sezione di Napoli, Gruppo collegato di Salerno, Via Giovanni Paolo II, 132, I-84084 Fisciano (Sa), Italy}
\newcommand{\cnr}{CNR/SPIN, Fisciano (Sa), 84084, Italy}

\usepackage{xcolor}

\begin{document}
\title{Nonlinear thermal probe of the Higgs mode in Josephson junctions}

\author{Vincenzo Bruno\,\orcidlink{0009-0002-4358-6235}}
\email[]{vbruno@unisa.it}
\affiliation{\Salernodf}
\affiliation{\bonnpi}

\author{Roberta Citro\,\orcidlink{0000-0002-3896-4759}}
\affiliation{\Salernodf}
\affiliation{\cnr}

\author{Claudio Guarcello\,\orcidlink{0000-0002-3683-2509}}
\affiliation{\Salernodf}

\date{\today}

\begin{abstract}
We propose a thermometric protocol for detecting the superconducting
Higgs mode in a Josephson tunnel junction operated at zero voltage bias.
Using quasiclassical Green’s functions, we calculate the thermal response to second order 
in the irradiation strength, revealing a nonlinear DC thermal current dominated by the Higgs mode near resonance.
By solving the coupled thermal balance equations for the two superconducting
electrodes, we predict frequency-dependent heating and cooling of the
nonirradiated electrode arising from this thermal response.
In aluminum-based junctions, the temperature increase at the Higgs
resonance reaches tens of millikelvin at sub-terahertz driving frequencies,
providing a measurable thermometric signature of the Higgs mode.
\end{abstract}

\maketitle
\raggedbottom

\paragraph{Introduction---}
Spontaneous symmetry breaking provides a general framework
for understanding continuous phase transitions~\cite{landau1937phase,
beekman2019introduction}. Fluctuations of the amplitude of the
order parameter can give rise to a collective excitation known
as the amplitude, or Higgs, mode~\cite{pekker2015amplitude}.
The connection between spontaneous symmetry breaking and
collective excitations in gauge theories first emerged in
superconductivity~\cite{anderson1958coherent,nambu1960quasi,
anderson1963plasmons} and subsequently became central to
electroweak theory~\cite{higgs1964broken}.
In condensed matter, signatures of the Higgs mode were first
identified by Raman spectroscopy in superconducting
NbSe$_2$~\cite{sooryakumar1980raman,littlewood1981gauge,
littlewood1982amplitude}.  

In superconductors, the Higgs mode corresponds to coherent
oscillations of the amplitude of the complex superconducting order
parameter $\Delta(T)$. Its quadratic coupling to the vector
potential allows an external electromagnetic drive at frequency
$\omega$ to induce oscillations of the superconducting gap
at $2\omega$, which are resonantly enhanced when
$\hbar\omega=\Delta(T)$~\cite{shimano2020higgs}.
Such dynamics have been investigated experimentally through
terahertz pump--probe measurements and phase-sensitive
spectroscopy~\cite{matsunaga2013higgs,matsunaga2014light,
matsunaga2017polarization,katsumi2018higgs,
Nakamura2019Infrared,chu2020phase}.
Theoretical studies have further explored the possibility
of detecting Higgs signatures in charge and spin transport
through superconducting hybrids and in the Josephson current
of driven junctions~\cite{silaev2020spin,tang2020signatures,
vallet2023higgs,vallet2024anderson,lahiri2025ac,
lahiri2026signatures}.
Related amplitude modes have been
observed in ultracold atomic superfluids~\cite{endres2012higgs, Citro2020Lattice} and quantum
antiferromagnets~\cite{hong2017higgs}.

In this Letter, we propose a thermometric protocol for
detecting the superconducting Higgs mode in a Josephson
tunnel junction initially in thermal equilibrium and operated
at zero voltage bias. By irradiating one of the
superconducting electrodes, we investigate the thermal
response of the junction at second order in the
irradiation strength. The driven gap oscillations generate
a nonlinear DC thermal current enhanced at the Higgs
resonance, producing a measurable temperature change in
the nonirradiated electrode.
This provides an alternative to electrical transport
probes by converting the high-frequency dynamics of the Higgs
mode into a temperature signal accessible through DC
measurements.
The proposed protocol builds on experimental techniques
established in superconducting caloritronics and electron
thermometry~\cite{giazotto2012josephson,martinez2014coherent,HwangSothmann2020,fornieri2017towards,Ligato2022Thermal,pekola2021colloquium,karimi2024bolometric,Gumus2023PhaseSlip,Guarcello2023Symmetries,Guarcello2016ThermalDiffraction,Guarcello2018Solitonic}

\begin{figure}[b!]
    \centering
    \includegraphics[width=0.8\columnwidth]{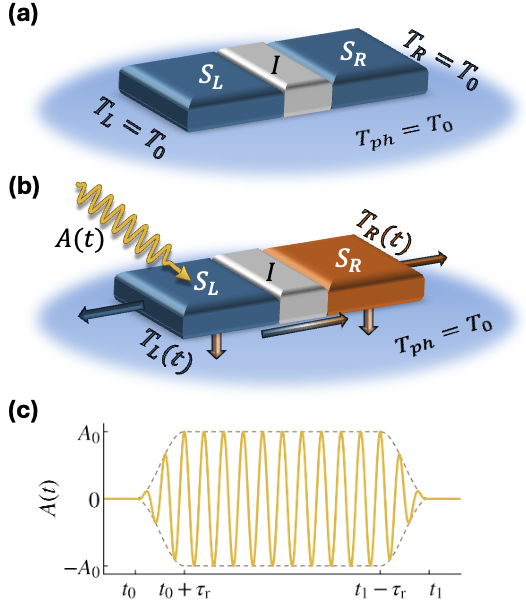}
    \caption{SIS junction and irradiation protocol.
    (a) Before irradiation, the superconducting electrodes
    $S_L$ and $S_R$, separated by the insulating barrier $I$,
    are in thermal equilibrium with the phonon bath at $T_0$.
    (b) During irradiation, the drive $A(t)$ acts only on
    $S_L$, and the electronic temperatures $T_L(t)$ and
    $T_R(t)$ evolve according to their respective thermal
    balances. The arrows indicate positive thermal currents from $S_L$ to
    $S_R$ and from the electrodes to the bath and contacts.
    The right SIN current is defined opposite to the right-contact arrow.
    (c) Schematic time dependence of the vector potential
    $A(t)=A_0s(t)\cos(\omega t)$. The dashed lines show the
    envelope $\pm A_0 s(t)$, with smooth turn-on and turn-off
    ramps of duration $\tau_{\mathrm r}$ at the beginning
    and end of the irradiation interval $[t_0,t_1]$.}
    \label{fig:1}
\end{figure}

\paragraph{The model---}
We consider a superconductor--insulator--superconductor (SIS)
tunnel junction formed by two BCS superconducting electrodes,
$S_L$ and $S_R$, in the diffusive regime, with superconducting
phases $\phi_L$ and $\phi_R$, respectively
~\cite{belzig1999quasiclassical}.
 Their zero-temperature gaps are $\Delta_{L,0}$ and $\Delta_{R,0}=\Delta_{L,0}-\delta$, where $\delta>0$ is the gap asymmetry at zero temperature. 
For each electrode $j=L,R$, the zero-temperature gap is related to its critical temperature $T_{c,j}$ by $\Delta_{j,0}\simeq 1.764\,k_B T_{c,j}$. In the numerical calculations, we use $\Delta_j(T)=\Delta_{j,0}\tanh[1.74\sqrt{T_{c,j}/T-1}]$ at $0<T<T_{c,j}$. The junction is operated at zero voltage bias and fixed phase difference $\varphi=\phi_L-\phi_R$.

We model the electrodes as thermally uniform electronic islands of volumes $V_L$ and $V_R$, with temperatures $T_L(t)$ and $T_R(t)$. Each island is in thermal contact with a common phonon bath at $T_{\mathrm{ph}}=T_0$, representing the phonons of the deposited substrate supporting the junction, and is coupled to a normal-metal reservoir at $T_0$ through a normal-metal--insulator--superconductor (NIS) contact at zero bias. The left island has an additional thermal link to the reservoir 
at $T_0$, in parallel with its NIS contact. Initially, the system 
is in thermal equilibrium at $T_0$, with $T_L(0)=T_R(0)=T_0$. 

As shown in Fig.~\ref{fig:1}, only $S_L$ is irradiated, from $t_0$ to $t_1$. The drive is linearly polarized parallel to the junction interface,
with vector potential $A(t)=A_0s(t)\cos(\omega t)$, where $\omega$ is the angular frequency and $A_0$ is the amplitude maximum. The envelope rises from zero to one as $s(t)=\sin^2[\pi(t-t_0)/(2\tau_{\mathrm r})]$ between $t_0$ and $t_0+\tau_{\mathrm r}$. It remains at one until $t_1-\tau_{\mathrm r}$ and then falls to zero as $s(t)=\sin^2[\pi(t_1-t)/(2\tau_{\mathrm r})]$. The drive is zero outside the irradiation interval.

The irradiation energy scale is $W_A=D_L e^2 A_0^2/\hbar$, where $D_L$ is the diffusion coefficient of $S_L$ and $e$ is the magnitude of the electron charge. The drive at frequency $\omega$ induces a modulation of the superconducting gap of $S_L$ at twice the driving frequency~\cite{TsujiNomura2020Higgs}.  We approximate the gap of $S_L$ at temperature $T_0$ as \cite{shimano2020higgs, vallet2024anderson}
\begin{equation}
    \label{eq:gap modulation}
    \Delta_L(t)=\Delta_L(T_0)+\Delta_2(\omega)e^{-2i\omega t}
    +\Delta_2^*(\omega)e^{2i\omega t},
\end{equation}
where $\Delta_2(\omega)$ is the complex amplitude of the gap second harmonics. In the weak-drive regime, this amplitude is linear in the irradiation strength $\alpha$, $\alpha\equiv W_A/\Delta_L(T_0)\ll1$~\footnote{The expansion parameter $\alpha$ measures the irradiation-induced
depairing energy $W_A$ relative to the equilibrium gap.
Terms linear and quadratic in $\alpha$ are linear and quadratic in
$W_A$ and of second and fourth order in $A_0$, respectively.},  and is resonantly enhanced at $\hbar\omega=\Delta_L(T_0)$~\cite{shimano2020higgs}. Away from resonance, the modulation is small compared with the equilibrium gap $\Delta_L(T_0)$. 
The drive also induces a small static correction to the gap $\Delta_L$~\cite{ChangScalapino1977Gap,Tikhonov2018Microwave}, it simply renormalizes the equilibrium gap $\Delta_L(T_0)$ and is absorbed into it~\cite{tang2020signatures,BrunoThermalCharacterization2026}.

\paragraph{Thermal current---}
We compute the thermal current through the SIS junction to second order in $\alpha$ using quasiclassical circuit theory~\cite{belzig1999quasiclassical}. In terms of the quasiclassical Green's functions $\check g_L$ and $\check g_R$ of the two electrodes, the current reads
\begin{equation}
    \dot Q(t)
    =
    \frac{G_t}{16e^2}
    \int_{-\infty}^{+\infty}d\epsilon\,\epsilon\,
    \left\langle
        \operatorname{Tr}_{N}
        \left\{
            \hat\tau_0
            \left[\check g_L,\check g_R\right]_{\circ}^{K}
        \right\}
    \right\rangle_{p_F}.
    \label{Circuit_theory_thermalcurrent}
\end{equation}
Here, $\epsilon$ is measured from the common electrochemical potential, $\langle\cdots\rangle_{p_F}$ denotes the average over the direction of the Fermi momentum, and $\operatorname{Tr}_{N}$ denotes the trace over particle--hole Nambu space. $G_t$ represents the normal-state conductance. The superscript $K$ selects the Keldysh component, and the subscript $\circ$ denotes the time convolution in the commutator~\cite{rammer1986quantum,belzig1999quasiclassical}. The Nambu--Keldysh structure of the Green's functions and the identity matrix $\hat\tau_0$ are given in Appendix A.

In the diffusive regime, where the elastic mean free path $l$ is much shorter than the superconducting coherence length $\xi_0$, the Green's functions are approximately isotropic on the Fermi surface and obey the Usadel equation~\cite{usadel1970generalized,belzig1999quasiclassical}. We describe $S_R$ by its equilibrium quasiclassical Green's function $\check g_R^{(0)}$. The external field drives $S_L$ out of equilibrium, and its quasiclassical Green's function has the Fourier representation
\begin{equation}
    \check g_L(t,t')
    =
    \sum_{n\in\mathbb Z}
    \int_{-\infty}^{+\infty}
    \frac{d\epsilon}{2\pi\hbar}\,
    e^{i\epsilon t'/\hbar}e^{-i\epsilon_n t/\hbar}
    \check g_n(\epsilon),
    \label{eq:fourier-green-function}
\end{equation}
where $\epsilon_n=\epsilon+n\hbar\omega$. Following the procedure in Appendix B, we expand $\check g_L(t,t')$ through second order in $\alpha$ and obtain
\begin{equation}
\begin{aligned}
\check g_L(t,t')\simeq{}&
\int_{-\infty}^{+\infty}\frac{d\epsilon}{2\pi\hbar}\,
e^{-i\epsilon(t-t')/\hbar}
\Bigl\{\check g_L^{(0)}(\epsilon)\\
&+\alpha\bigl[
    \check g_2^{(1)}e^{-2i\omega t}
   +\check g_{-2}^{(1)}e^{2i\omega t}
\bigr]\\
&+\alpha^2\bigl[
    \delta\check g_0^{(2)}
   +\check g_4^{(2)}e^{-4i\omega t}
   +\check g_{-4}^{(2)}e^{4i\omega t}
\bigr]\Bigr\}.
\end{aligned}
\label{eq:green-drive-expansion}
\end{equation}
Here, $\check g_L^{(0)}$ is the equilibrium Green's function of $S_L$. At first order in $\alpha$, the harmonics at $\pm2\omega$ contain a direct electromagnetic contribution and a contribution from the oscillating gap, $\check g_{\pm2}^{(1)}=\check g_{\pm2,A}^{(1)}+\check g_{\pm2,\Delta}^{(1)}$~\cite{vallet2023higgs,vallet2024anderson}. At second order in $\alpha$, the expansion contains harmonics at $\pm4\omega$ and a dc term $\delta\check g_0^{(2)}$. The dc term separates into direct field, mixed field--Higgs, and purely Higgs contributions, $\delta\check g_0^{(2)}=\delta\check g_{0,AA}^{(2)}+\delta\check g_{0,A\Delta}^{(2)}+\delta\check g_{0,\Delta\Delta}^{(2)}$~\cite{BrunoThermalCharacterization2026}.

\begin{figure*}[t]
    \centering
    \includegraphics[width=0.9\textwidth]{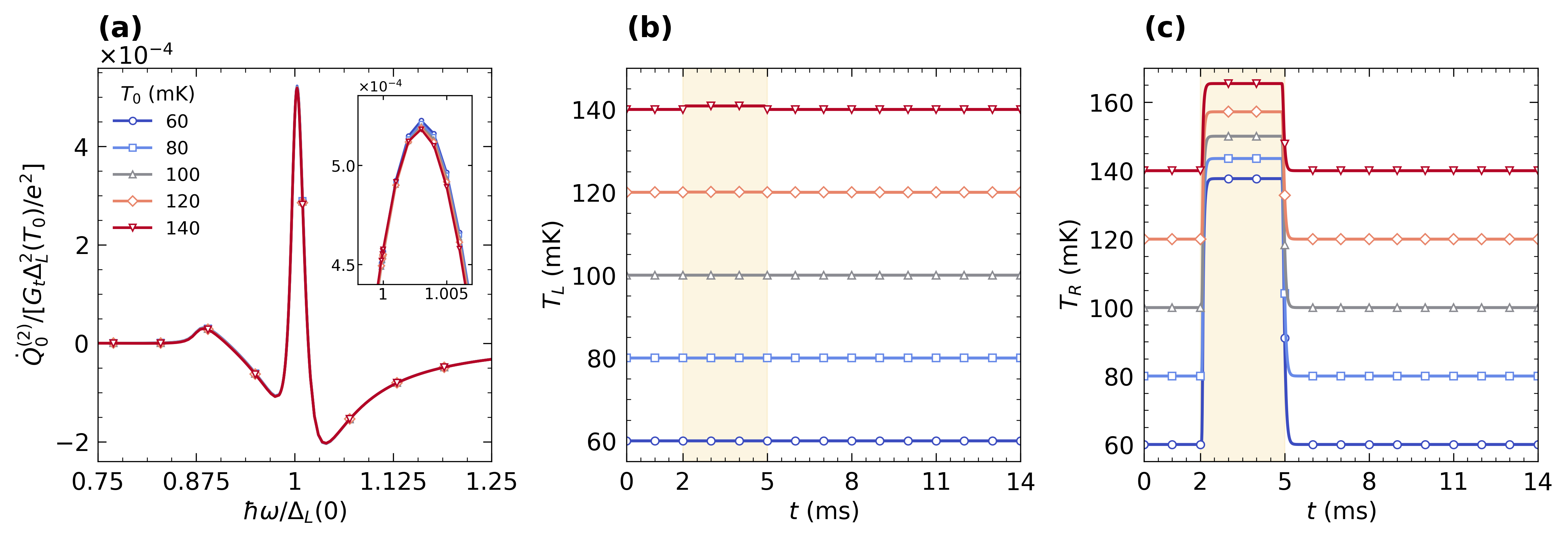}
    \caption{Thermal response of an SIS junction at zero voltage and phase $\varphi=0$, with gap asymmetry
    $\delta/\Delta_{L,0}=0.25$ and Dynes broadenings
    $\gamma_L=\gamma_R=0.01\Delta_{L,0}$.
    (a) Nonlinear DC thermal current $\dot Q_0^{(2)}$
    (quadratic in $\alpha$) versus $\hbar\omega/\Delta_{L,0}$
    at $T_L=T_R=T_0$ and $s(t)=1$ (inset: resonance region).
    (b),(c) Electronic temperatures $T_L(t)$ and $T_R(t)$,
    respectively, starting at $T_0$.
    The bath and reservoirs remain at $T_0$.
    The fixed drive amplitude corresponds to $\alpha=0.01$ at
    $T_0=120\,\mathrm{mK}$. In (b),(c), $\hbar\omega=\Delta_L(T_0)$.
    Shading marks irradiation from $t_0=2\,\mathrm{ms}$ to
    $t_1=5\,\mathrm{ms}$, with $\tau_{\mathrm r}=0.10\,\mathrm{ms}$.
    The parameters are $T_{c,L}=1.20\,\mathrm{K}$,
    $T_{c,R}=0.90\,\mathrm{K}$,
    $V_L=V_R=0.5\,\mu\mathrm{m}^3$,
    $G_t^{-1}=100\,\mathrm{k}\Omega$,
    $\Sigma_j=0.30\,\mathrm{nW}\,\mu\mathrm{m}^{-3}\mathrm{K}^{-5}$,
    $\nu_j=1.08\times10^{47}\,\mathrm{J}^{-1}\mathrm{m}^{-3}$,
    $R_{\mathrm{NIS},L}=1\,\mathrm{k}\Omega$,
    $R_{\mathrm{NIS},R}=20\,\mathrm{k}\Omega$, and
    $G_{\mathrm{add}}=50\,\mathrm{pW/K}$.
    The legend in (a) applies to all panels.}
    \label{fig:2}
\end{figure*}
\begin{figure*}[t]
    \centering
     \begin{minipage}[b]{\textwidth}
        \centering
\includegraphics[width=0.9\columnwidth]{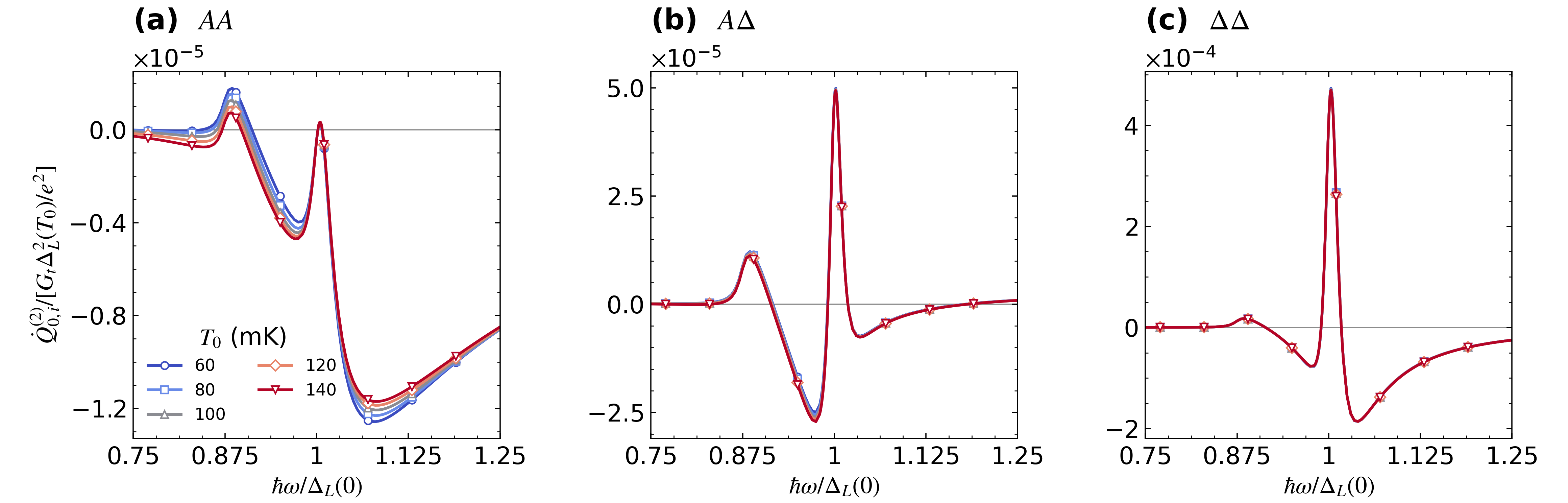}
 \end{minipage}
    \caption{Decomposition of the nonlinear DC thermal current
    $\dot Q_0^{(2)}$ in Fig.~\ref{fig:2}(a) into
    (a) the direct electromagnetic contribution
    $\dot Q_{0,AA}^{(2)}$, (b) the mixed field--Higgs
    contribution $\dot Q_{0,A\Delta}^{(2)}$, and
    (c) the purely Higgs contribution
    $\dot Q_{0,\Delta\Delta}^{(2)}$, as functions of
    $\hbar\omega/\Delta_{L,0}$ at $T_L=T_R=T_0$.
    The currents are expressed in units of
    $G_t\Delta_L^2(T_0)/e^2$. The vertical scales differ
    between panels. Colors and symbols identify the same
    initial temperatures as in Fig.~\ref{fig:2}.
    The Dynes broadenings are
    $\gamma_L=\gamma_R=0.01\Delta_{L,0}$.
    All other parameters are the same as in Fig.~\ref{fig:2}. The legend in panel (a) refers also to all the others.}
    \label{fig:4}
\end{figure*}

Substituting the expansion in Eq.~\eqref{eq:green-drive-expansion} and the equilibrium Green's function $\check g_R^{(0)}$ into Eq.~\eqref{Circuit_theory_thermalcurrent}, we obtain
\begin{equation}
    \label{Thermal current}
    \dot Q(t)=\dot Q_0+\dot Q_l(t)+\dot Q_{nl}(t)+O(\alpha^3),
\end{equation}
where $\dot Q_0$ is the Maki--Griffin current in the absence of irradiation~\cite{maki1965entropy}. The response linear in $\alpha$ is $\dot Q_l(t)=2\sum_{i=A,\Delta}\operatorname{Re}[\dot Q_{2,i}^{(1)}(\varphi)e^{-2i\omega t}]$. The response quadratic in $\alpha$ is $\dot Q_{nl}(t)=\dot Q_0^{(2)}(\varphi)+2\operatorname{Re}[\dot Q_4^{(2)}(\varphi)e^{-4i\omega t}]$, which we refer to as the nonlinear thermal response. The current harmonics include their respective factors of $\alpha$ and $\alpha^2$. Explicit expressions for $\dot Q_0$, $\dot Q_{2,i}^{(1)}$, and $\dot Q_0^{(2)}$ are given in Appendix C.
The drive period $\mathcal{T}=2\pi/\omega$ is much shorter than both the thermal response time and the ramp duration~\footnote{For $T_{c,L}=1.20\,\mathrm K$, the resonance frequency
$\omega/(2\pi)\simeq44\,\mathrm{GHz}$ gives $\mathcal T\simeq23\,\mathrm{ps}$.
Electron--phonon relaxation in superconducting aluminum takes
$0.1$--$1\,\mu\mathrm s$ at $0.5$--$1\,\mathrm K$ and longer at lower
temperatures~\cite{Guarcello2017Hysteretic}, while the thermal
evolution in Fig.~\ref{fig:2}(b,c) occurs on millisecond scales.}. The electrode temperatures and the drive envelope therefore change negligibly over one period. For $s(t)=1$, the terms at $2\omega$ and $4\omega$ average to zero at fixed electrode temperatures, leaving
\begin{equation}
\label{averange,Q}
\overline{\dot Q}
=\frac{1}{\mathcal{T}}\int_t^{t+\mathcal{T}}dt'\,\dot Q(t')
=\dot Q_0+\dot Q_0^{(2)}(\varphi)+O(\alpha^3).
\end{equation}
Thus, only the Maki--Griffin current and the DC component of the nonlinear thermal response, $\dot Q_0^{(2)}$, survive averaging over a drive period. 
To characterize the intrinsic thermal response of the irradiated SIS junction, we first evaluate the thermal current at fixed and equal electrode temperatures $T_L=T_R=T_0$, with the drive envelope set to $s(t)=1$. Under these conditions, the Maki--Griffin current vanishes, and the leading driven contribution to the thermal current averaged over a drive period is the nonlinear DC response shown in Fig.~\ref{fig:2}(a). This response is the sum of $\dot Q_{0,AA}^{(2)}$, $\dot Q_{0,A\Delta}^{(2)}$, and $\dot Q_{0,\Delta\Delta}^{(2)}$, shown separately in Fig.~\ref{fig:4} of the End Matter. Near the Higgs resonance, the purely Higgs term $\dot Q_{0,\Delta\Delta}^{(2)}$ dominates the peak, with a smaller contribution from the mixed term and a much weaker direct field contribution. When the thermal evolution of the electrodes is considered, the current is evaluated at their instantaneous temperatures, and the Maki--Griffin contribution becomes finite as a temperature difference develops across the junction.

\paragraph{Thermal balance---}
The temperature $T_R(t)$ can be monitored by tunnel-junction thermometry~\cite{giazotto2006opportunities,Zgirski2018Nanosecond}. We determine the time evolution of the electronic temperatures
$T_L(t)$ and $T_R(t)$ by applying energy conservation to both
electrodes~\cite{Guarcello2018ThermalMemory,Guarcello2018Phase}.
The thermal current through the SIS junction, averaged over a
drive period, describes the energy transferred from $S_L$ to $S_R$.
It therefore enters the energy conservation equations of the two
electrodes with opposite signs.
Each electrode sustains a thermal current to the common phonon
bath at $T_{\mathrm{ph}}=T_0$ and to its normal-metal reservoir at
$T_0$ through the corresponding NIS contact. Moreover, since the irradiated electrode $S_L$ absorbs energy from
the external field, it is connected to the reservoir at $T_0$
through an additional thermal link, which may be implemented using engineered Al/Cu contacts or normal-metal quasiparticle traps~\cite{Peltonen2010Thermal,Riwar2016Traps,Maillet2020,Rajauria2012}.
This additional thermal link limits the increase in $T_L$,
which could otherwise prevent the system from reaching a stationary
thermal state.
First, we evaluate the electron--phonon thermal current in each electrode
using the superconducting collision kernel of
Ref.~\cite{Timofeev2009Recombination}, with Dynes-broadened
spectral functions. For $j=L,R$, it reads
\begin{equation}
\begin{aligned}
\dot Q_{e\text{-}ph,j}={}&
-\frac{\Sigma_j V_j}{96\zeta(5)k_B^5}
\int_{-\infty}^{\infty}\!dE
\int_{-\infty}^{\infty}\!d\epsilon\\
&\times E\epsilon^2\operatorname{sgn}(\epsilon)\,
\mathcal M_j(E,E+\epsilon)\mathcal B_j(E,\epsilon),
\end{aligned}
\label{eq:eph}
\end{equation}
where $\Sigma_j$ is the volumetric electron--phonon heat-transfer
coefficient of electrode $j$, $k_B$ is the Boltzmann constant,
and $\zeta$ is the Riemann zeta function. Moreover,
\begin{equation}
\begin{aligned}
\mathcal M_j(E,E')={}&N_j(E)N_j(E')-M_j(E)M_j(E'),\\
\mathcal B_j(E,\epsilon)={}&
\coth\!\left(\frac{\epsilon}{2k_BT_{\rm ph}}\right)
\left[F_j(E)-F_j(E+\epsilon)\right]\\
&+1-F_j(E)F_j(E+\epsilon),
\end{aligned}
\label{eq:eph_factors}
\end{equation}
with $E'=E+\epsilon$ and $F_j(E)=\tanh[E/(2k_BT_j)]$.
The spectral functions $N_j$ and $M_j$ are defined in Appendix C.
The electron--phonon thermal current vanishes at
$T_j=T_{\mathrm{ph}}$ and is positive when the electrode is
hotter than the bath.

The thermal current from electrode $j$ to its normal-metal
reservoir through the NIS contact at zero voltage
bias is~\cite{giazotto2006opportunities,ONeil2012Traps}
\begin{equation}
\dot Q_{\mathrm{NIS},j}
=\frac{2}{e^2 R_{\mathrm{NIS},j}}\int_0^\infty\!dE\,E N_j(E)\left[f(E,T_j)-f(E,T_0)\right],
\label{eq:nis-heat}
\end{equation}
where $R_{\mathrm{NIS},j}$ is the normal-state tunnel
resistance and $f(E,T)=[1+\exp(E/k_BT)]^{-1}$.

We describe the additional thermal link of $S_L$ to the reservoir at $T=T_0$ phenomenologically by
$\dot Q_{\mathrm{add}}=G_{\mathrm{add}}(T_L-T_0)$,
where $G_{\mathrm{add}}$ is its effective thermal
conductance to the reservoir~\cite{Kivioja2003}.

The power absorbed by $S_L$ is obtained from the dissipative
part $\sigma_{1,L}(\omega,T_L)$ of the optical conductivity.
For a spatially uniform drive with slowly varying envelope,
the electric-field amplitude is approximately
$\omega A_0 s(t)$. The absorbed power averaged over a drive period is~\cite{GurevichKubo2017,kubo2012statistical}
\begin{equation}
P_{\mathrm{abs}}(t,T_L)=
\frac{V_L}{2}\sigma_{1,L}(\omega,T_L)
\omega^2 A_0^2 s^2(t).
\label{eq:absorbed-power}
\end{equation}
We use the Mattis--Bardeen conductivity in the dirty
BCS limit~\cite{MattisBardeen1958}.

The electronic internal energy of electrode $j$ changes at
the rate $dU_j/dt=C_j(T_j)\dot T_j$, where $C_j(T_j)$ is the
total electronic heat capacity of the island.
Taking the positive direction of $\overline{\dot Q}$ to be
from $S_L$ to $S_R$, the coupled thermal balance equations read
\begin{equation}
\begin{aligned}
C_L(T_L)\dot T_L
={}&P_{\mathrm{abs}}(t,T_L)-\overline{\dot Q}(t,T_L,T_R)
-\dot Q_{e\text{-}ph,L}(T_L,T_0)\\
&-\dot Q_{\mathrm{NIS},L}(T_L,T_0)
-G_{\mathrm{add}}(T_L-T_0),\\[4pt]
C_R(T_R)\dot T_R
={}&\overline{\dot Q}(t,T_L,T_R)
-\dot Q_{e\text{-}ph,R}(T_R,T_0)\\
&+\dot Q_{\mathrm{SIN},R}(T_0,T_R),
\end{aligned}
\label{Thermalbalanceequation}
\end{equation}
where
$\dot Q_{\mathrm{SIN},R}(T_0,T_R)
=-\dot Q_{\mathrm{NIS},R}(T_R,T_0)$.
The current through the SIS junction is evaluated as
$\overline{\dot Q}=\dot Q_0+s^4(t)\dot Q_0^{(2)}$,
where $\dot Q_0^{(2)}$ is the nonlinear DC thermal current
evaluated for $s(t)=1$. All thermal currents are computed at the
instantaneous electrode temperatures, with
$T_L(0)=T_R(0)=T_0$ and $T_{\mathrm{ph}}=T_0$.
The resulting temperature $T_R(t)$ thus provides a direct probe of the rectified thermal current through the junction.

We obtain the heat capacity of each electrode from its
electronic entropy $\mathcal S_j(T_j)$,
\begin{equation}
C_j(T_j)=T_j\frac{d\mathcal S_j}{dT_j},
\label{eq:heat_capacity}
\end{equation}
where
\begin{equation}
\begin{aligned}
\mathcal S_j(T_j)
={}&-4k_B\nu_j V_j\int_0^\infty dE\,N_j(E,T_j)\\
&\times\bigl[f_j\ln f_j+(1-f_j)\ln(1-f_j)\bigr],
\end{aligned}
\label{eq:electronic_entropy}
\end{equation}
with $f_j=f(E,T_j)$ and $\nu_j$ is the normal-state
density of states per spin and per unit volume.
The latter is related to the volumetric Sommerfeld
coefficient $\gamma_{\mathrm{Som},j}$ by
$\nu_j=3\gamma_{\mathrm{Som},j}/(2\pi^2k_B^2)$.
We use $\gamma_{\mathrm{Som},j}=135\,\mathrm{J}\,\mathrm{m}^{-3}
\mathrm{K}^{-2}$ for both electrodes~\cite{Phillips1959Heat}.
The derivative includes the temperature dependence of both
$f_j$ and the equilibrium gap $\Delta_j(T_j)$, with the
Dynes broadening held fixed.

\begin{figure}[!b]
        \centering
\includegraphics[width=\columnwidth]{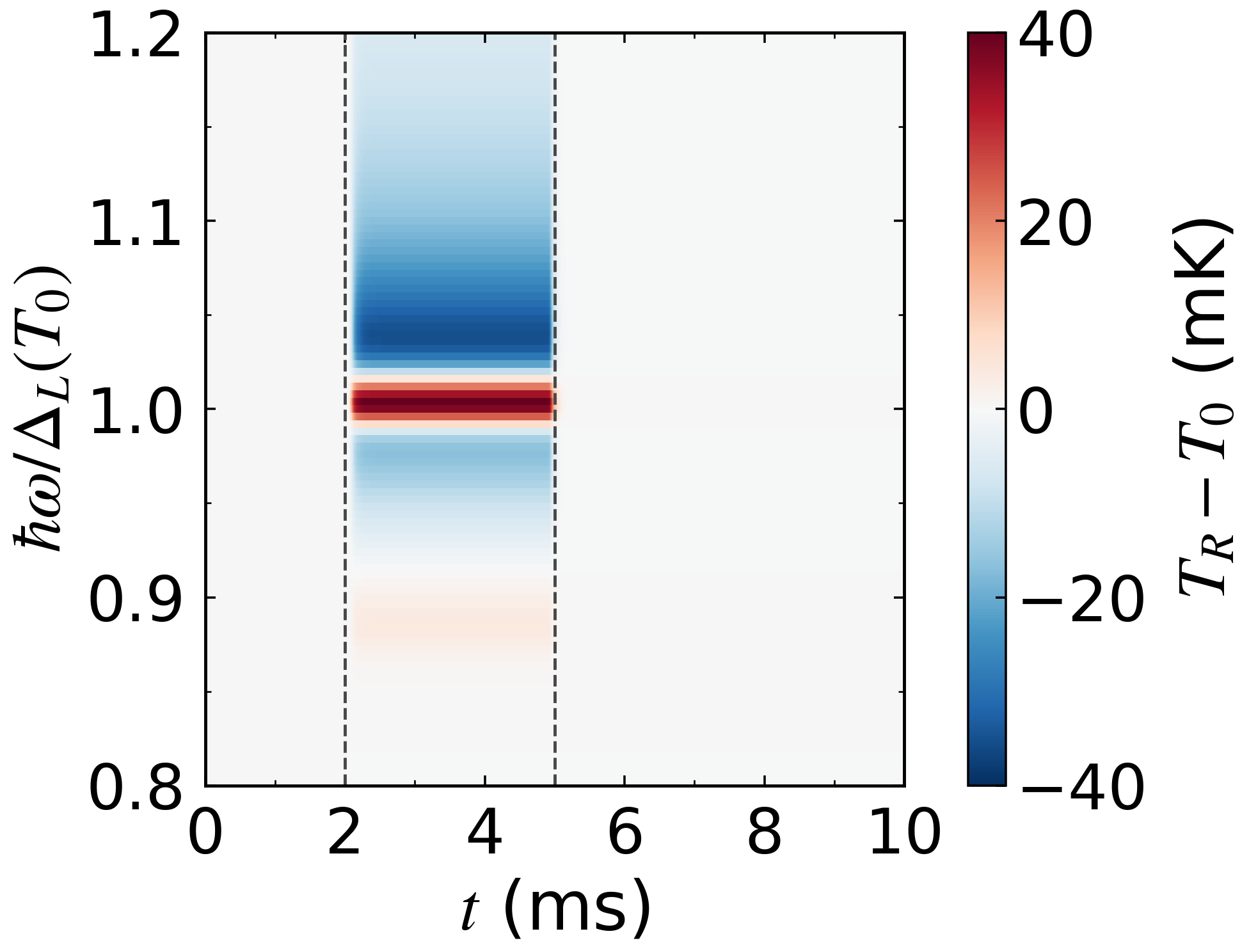}
    \caption{Temperature change \(T_R(t)-T_0\) of the right electrode, in mK, as a function of time and normalized driving frequency \(\hbar\omega/\Delta_L(T_0)\), for \(T_0=120\,\mathrm{mK}\). The map spans \(0\leq t\leq10\,\mathrm{ms}\) and \(0.8\leq\hbar\omega/\Delta_L(T_0)\leq1.2\), sampled at 101 driving frequencies. Positive and negative values indicate heating and cooling relative to \(T_0\), respectively. The vertical dashed lines mark the beginning and end of irradiation. The Dynes broadenings are $\gamma_L=\gamma_R=0.01\Delta_{L,0}$. All other parameters are the same as in Fig.~\ref{fig:2}.}
    \label{fig:3}
\end{figure}

\paragraph{Results---}
The main results of this Letter are shown in
Figs.~\ref{fig:2} and \ref{fig:3}.
The frequency dependence of the nonlinear DC thermal current
in Fig.~\ref{fig:2}(a) translates into a variation of the
electronic temperature of the right electrode.
At the Higgs resonant condition $\hbar\omega=\Delta_L(T_0)$, the thermal current through the
junction produces an increase in $T_R$, as shown in
Fig.~\ref{fig:2}(c) during the irradiation interval, highlighted in yellow. This increase becomes more pronounced
at lower initial temperatures, reaching approximately
$78\,\mathrm{mK}$ and $37\,\mathrm{mK}$ for
$T_0=60\,\mathrm{mK}$ and $120\,\mathrm{mK}$, respectively.
At higher temperatures, the increase is progressively reduced
as thermal coupling to the external reservoirs and the phonon
bath becomes more effective.

The frequency dependence of the thermometric response is
shown in Fig.~\ref{fig:3} for $T_0=120\,\mathrm{mK}$.
Both heating and cooling of $S_R$ can be observed,
depending on the sign of the nonlinear DC thermal current.
The possibility of controlling thermal transport through
electromagnetic irradiation has also been explored in
driven superconducting junctions~\cite{Virtanen2014Thermal,Hijano2023Microwave,Gumus2023PhaseSlip}.
In our system, the pronounced heating near
$\hbar\omega=\Delta_L(T_0)$ and the cooling regions
away from resonance reflect the characteristic frequency
dependence of the nonlinear thermal response in
Fig.~\ref{fig:2}(a).
The predicted millikelvin temperature shifts over millisecond
pulses are accessible to on-chip electron thermometry
techniques~\cite{martinez2014coherent,Zgirski2018Nanosecond,Gumus2023PhaseSlip}.
The heating and cooling of $S_R$ reflect the maximum and
minimum of the nonlinear DC thermal current in Fig.~\ref{fig:2}(a).
As shown in Fig.~\ref{fig:4} of the End Matter, the resonant
maximum is dominated by the purely Higgs contribution, while
the minimum also contains a non-negligible contribution from
the direct electromagnetic response.
The pronounced temperature increase at resonance thus provides
a thermometric signature of the Higgs mode.

The thermal contacts establish stationary temperatures during
irradiation. The left NIS contact and additional link remove
energy absorbed by $S_L$.
As shown in Fig.~\ref{fig:2}(b), the resulting temperature
variation is negligible at low temperatures and remains
below $1\,\mathrm{mK}$ over the entire temperature range
considered.
This limits heating of $S_L$ allowing the system to reach a stationary thermal state.

The right NIS contact is particularly important in the
low-temperature cooling regime. When $T_R<T_0$, the electron--phonon thermal current is directed
from the bath to $S_R$. At sufficiently low temperatures,
the limited population of thermally excited phonons can make
this current too small to compensate for the thermal current
leaving $S_R$ through the SIS junction. The normal-metal
reservoir supplies an additional thermal current to $S_R$,
allowing stationary temperatures to be reached also in the
cooling regions shown in Fig.~\ref{fig:3}.
Its tunnel resistance also controls the temperature increase
at resonance.

\paragraph{Conclusion---}
In this Letter, we have proposed a thermometric protocol
for detecting the superconducting Higgs mode in a Josephson
tunnel junction. The protocol relies on the nonlinear thermal
response of the junction, through which the driven oscillations
of the superconducting gap are rectified into a DC thermal
current. We have shown that this current produces a measurable
variation of the electronic temperature, providing access
to the high-frequency dynamics of the Higgs mode through
dc thermometry. The proposed scheme builds on experimental
techniques already established in superconducting
caloritronics~\cite{Ligato2022Thermal,pekola2021colloquium,karimi2024bolometric,Gumus2023PhaseSlip}.
Its implementation in aluminum-based junctions is particularly
appealing, as the small superconducting gap places the Higgs
resonance in the microwave range, at frequencies of the order
of tens of GHz. More broadly, these findings open a route
toward detecting collective excitations in superconductors
through DC thermal transport measurements.

\par\vspace{0.7\baselineskip}
\paragraph{Acknowledgments—}R.C. acknowledges support by the PNRR MUR
Project No. PE0000023 “National Quantum Science and
Technology Institute” (NQSTI), through the cascade funding
projects TOPQIN and SPUNTO.
\par\vspace{0.7\baselineskip}
\paragraph{Data availability—}The supporting data for this Letter are available upon reasonable request.

\bibliographystyle{apsrev4-2}
\bibliography{bibliography}

\onecolumngrid
\begin{center}
  \large\bfseries End Matter
\end{center}
\twocolumngrid

\paragraph{Appendix A: Quasiclassical Green's functions ---}
For each electrode $j=L,R$, the quasiclassical Green's function $\check g_j(t,t')$ is a matrix in Nambu--Keldysh space. In the triangular Keldysh representation,
\begin{equation}
    \check g_j =
    \begin{pmatrix}
        \hat g_j^R & \hat g_j^K\\
        0 & \hat g_j^A
    \end{pmatrix}.
\end{equation}
The retarded, advanced, and Keldysh components $\hat g_j^{R,A,K}$ are $2\times2$ matrices in particle--hole (Nambu) space. In this basis, the identity $\hat\tau_0$ and the Pauli matrices $\hat\tau_{1,2,3}$ are
\begin{equation}
\begin{aligned}
    \hat\tau_0 &=
    \begin{pmatrix} 1 & 0 \\ 0 & 1 \end{pmatrix},
    &\qquad
    \hat\tau_1 &=
    \begin{pmatrix} 0 & 1 \\ 1 & 0 \end{pmatrix},\\[4pt]
    \hat\tau_2 &=
    \begin{pmatrix} 0 & -i \\ i & 0 \end{pmatrix},
    &\qquad
    \hat\tau_3 &=
    \begin{pmatrix} 1 & 0 \\ 0 & -1 \end{pmatrix}.
\end{aligned}
\label{eq:nambu-pauli}
\end{equation}
Their extensions to Nambu--Keldysh space are $\check\tau_i=\hat 1_K\otimes\hat\tau_i$ for $i=0,1,2,3$, where $\hat 1_K$ is the $2\times2$ identity in Keldysh space.

The Fermi-surface average in Eq.~\eqref{Circuit_theory_thermalcurrent} is $\langle X\rangle_{p_F}=\int d\Omega_p\,X/(4\pi)$, where $\Omega_p$ denotes the solid angle of the momentum direction.
Products of two-time Green's functions are time convolutions, $(X\circ Y)(t,t')=\int dt''\,X(t,t'')Y(t'',t')$, and $[X,Y]_\circ=X\circ Y-Y\circ X$. The Keldysh block of the commutator in Eq.~\eqref{Circuit_theory_thermalcurrent} is therefore
\begin{equation}
[\check g_L,\check g_R]^K_\circ
=\hat g_L^R\circ\hat g_R^K+\hat g_L^K\circ\hat g_R^A-\hat g_R^R\circ\hat g_L^K-\hat g_R^K\circ\hat g_L^A.
\end{equation}
Before taking the energy integral, this block is expressed in the mixed time--energy representation by Fourier transforming the relative time at fixed center time.
In the absence of irradiation, the equilibrium Green's functions of electrode $j$ at temperature $T_j$ are
\begin{equation}
\begin{aligned}
\hat g_j^{R,A}(\epsilon)
&=n_j^{R,A}\hat\tau_3+
f_j^{R,A}e^{i\phi_j\hat\tau_3}i\hat\tau_2,\\
n_j^{R,A}(\epsilon)
&=\frac{\epsilon\pm i\gamma_j}{s_j^{R,A}(\epsilon)},\quad
f_j^{R,A}(\epsilon)
=\frac{\Delta_j}{s_j^{R,A}(\epsilon)}.
\end{aligned}
\end{equation}
Here $\Delta_j=\Delta_j(T_j)$ and $\gamma_j>0$ is the Dynes broadening. Here $s_j^R=\sqrt{(\epsilon+i\gamma_j)^2-\Delta_j^2}$ is taken on the retarded branch, with $s_j^R\sim\epsilon+i\gamma_j$ at large $|\epsilon|$, and $s_j^A=-[s_j^R]^*$. The equilibrium Keldysh component is $\hat g_j^K=(\hat g_j^R-\hat g_j^A)\tanh[\epsilon/(2k_BT_j)]$, where $k_B$ is the Boltzmann constant. 

\paragraph{Appendix B: Perturbative approach---}
In the diffusive regime, the quasiclassical Green's function obeys the Usadel equation~\cite{usadel1970generalized,belzig1999quasiclassical}
\begin{equation}
\begin{aligned}
&-i\hbar D\,\boldsymbol{\nabla}_{\!A}\!\cdot
(\check g\circ\boldsymbol{\nabla}_{\!A}\check g)
+\{i\hbar\check\tau_3\partial_t,\check g\}\\
&\quad+[\Delta(t)e^{i\theta\check\tau_3}i\check\tau_2,\check g]_\circ=0,
\end{aligned}
\label{Usadel, equation}
\end{equation}
where $D=v_Fl/3$ is the diffusion coefficient, $v_F$ is the Fermi velocity, and $\theta$ is the superconducting phase. The vector potential enters through the covariant gradient
\begin{equation}
\boldsymbol{\nabla}_{\!A}
=\boldsymbol{\nabla}
-\frac{ie}{\hbar}
[\mathbf A(t)\check\tau_3,.]_\circ .
\end{equation}

The quasiclassical Green's function satisfies the normalization condition
\begin{equation}
(\check g_L\circ\check g_L)(t,t')
=\check\tau_0\,\delta(t-t').
\label{eq:quasiclassical-normalization}
\end{equation}
For a spatially homogeneous electrode $S_L$ driven by a uniform, linearly polarized field, the ordinary spatial gradients vanish. Thus, using Eq.~\eqref{eq:quasiclassical-normalization} to simplify the remaining covariant-gradient term and choosing the gauge $\phi_L=0$, we obtain
\begin{equation}
\begin{aligned}
&\{i\hbar\check\tau_3\partial_t,\check g_L\}
+[\Delta_L(t)i\check\tau_2,\check g_L]_\circ\\
&\qquad
+\frac{iD_Le^2}{\hbar}
[A\check\tau_3\circ\check g_L\circ A\check\tau_3,
 \check g_L]_\circ
=0 .
\end{aligned}
\label{eq:homogeneous-driven-usadel}
\end{equation}
The nonequilibrium gap satisfies the self-consistency equation~\cite{tinkham2004introduction}
\begin{equation}
\Delta_L(t)
=-\frac{i\pi\hbar\lambda}{4}
\operatorname{Tr}_N\!\left[
\left\langle\hat\tau_2\hat g_L^K(t,t)\right\rangle_{p_F}
\right],
\label{eq:gap-self-consistency}
\end{equation}
where $\lambda$ is the dimensionless pairing constant.

We insert the perturbative expansion in
Eq.~\eqref{eq:green-drive-expansion} into the Usadel and
normalization equations. At first order in $\alpha$ we solve
for the $\pm2\omega$ harmonics. The gap harmonic $\Delta_2$ is fixed by imposing Eq.~\eqref{eq:gap-self-consistency} on the $2\omega$ component of the first-order Keldysh Green's function.
With the gap approximation in Eq.~\eqref{eq:gap modulation},
the second-order Green's function retains the rectification contribution generated
by the products of opposite first-order harmonics in the
normalization condition. Products of harmonics of the same
sign generate the $\pm4\omega$ response. Additional second-order static corrections from the
Usadel equation and gap self-consistency are beyond the
scope of this expansion~\cite{BrunoThermalCharacterization2026}.

\paragraph{Appendix C: Thermal current coefficients---}
At zeroth order in $\alpha$, the equilibrium Green's functions
of Appendix A give the Maki--Griffin current~\cite{maki1965entropy},
\begin{equation}
\dot Q_0=\frac{G_t}{e^2}\int d\epsilon\,\epsilon\,
[f(\epsilon,T_L)-f(\epsilon,T_R)](N_LN_R-M_LM_R\cos\varphi),
\label{eq:appendix-mg-current}
\end{equation}
Here, $f(\epsilon,T_j)$ is the Fermi--Dirac distribution defined in the main text, and all spectral functions are evaluated at $\epsilon$.
The normalized superconducting density of states and the
anomalous spectral function are $N_j=\operatorname{Re}n_j^R$
and $M_j=\operatorname{Re}f_j^R$, respectively, with the
equilibrium coefficients defined in Appendix A.
These functions also enter the electron--phonon and
NIS thermal currents.

For the driven terms, let $\mathbf g_{n,i}^{x,(m)}$
denote the pair of normal and anomalous Nambu
coefficients of the left Green's function with the overall factor
$\alpha^m$ extracted, at order $m$,
harmonic $n$, and channel $i$, with $x=R,A,K$.
The corresponding equilibrium pair on the right is
$\mathbf r^x(\epsilon)=(n_R^x(\epsilon),f_R^x(\epsilon))$,
with $\mathbf r^K=h_R(\mathbf r^R-\mathbf r^A)$ and $h_R(\epsilon)=1-2f(\epsilon,T_R)$.
For two such pairs $\mathbf u=(u_3,u_2)$ and
$\mathbf v=(v_3,v_2)$, define
$(\mathbf u,\mathbf v)_\varphi=u_3v_3-u_2v_2\cos\varphi$.
The two terms describe the quasiparticle and phase-dependent
interference contributions, respectively.

For the linear response, write $\mathbf g^x=\mathbf g_{2,i}^{x,(1)}(\epsilon_2,\epsilon)$,
$\mathbf r^x_0=\mathbf r^x(\epsilon)$ and
$\mathbf r^x_2=\mathbf r^x(\epsilon_2)$, with $i=A,\Delta$. The $2\omega$ harmonic coefficient is
\begin{equation}
\begin{aligned}
\dot Q_{2,i}^{(1)}
&=\frac{\alpha G_t}{8e^2}\int d\epsilon\,\epsilon_1
\bigl[(\mathbf g^R,\mathbf r_0^K)_\varphi\\
&\quad-(\mathbf g^A,\mathbf r_2^K)_\varphi
+(\mathbf g^K,\mathbf r_0^A-\mathbf r_2^R)_\varphi\bigr].
\end{aligned}
\label{eq:appendix-linear-current}
\end{equation}
The energy weight $\epsilon_1=(\epsilon+\epsilon_2)/2$
is the mean of the incoming and outgoing energies.
The same current kernel applies to the quadratic
$4\omega$ harmonic upon replacing $\mathbf g^x$ by
$\mathbf g_4^{x,(2)}(\epsilon_4,\epsilon)$,
$\mathbf r_2^x$ by $\mathbf r^x(\epsilon_4)$, $\epsilon_1$ by
$(\epsilon+\epsilon_4)/2$, and the overall factor
$\alpha$ by $\alpha^2$.

For the nonlinear DC response, the incoming and outgoing
energies coincide. To give the static correction explicitly,
we define, for $a,b\in\{A,\Delta\}$,
\begin{equation}
\check S_{ab}(\epsilon)=
\sum_{\eta=\pm1}
\check g_{2\eta,a}^{(1)}(\epsilon,\epsilon_{-2\eta})
\check g_{-2\eta,b}^{(1)}(\epsilon_{-2\eta},\epsilon).
\end{equation}
The normalization-generated dc correction in each channel is
\begin{equation}
\delta\check g_{0,i}^{(2)}
=-\tfrac12\check g_L^{(0)}\check S_i,
\label{eq:appendix-dc-normalization}
\end{equation}
where $\check S_i=\check S_{AA}$, $\check S_{A\Delta}+\check S_{\Delta A}$,
and $\check S_{\Delta\Delta}$ for $i=AA,A\Delta,\Delta\Delta$,
respectively. All dc matrices are evaluated at $\epsilon$.
Writing the normal and anomalous Nambu coefficients of
$\delta\hat g_{0,i}^{x,(2)}$ as
$\delta n_i^{x,(2)}$ and $\delta f_i^{x,(2)}$, respectively,
the nonlinear DC thermal current takes the explicit form
\begin{equation}
\dot Q_{0,i}^{(2)}(\varphi)=\frac{\alpha^2G_t}{4e^2}
\int d\epsilon\,\epsilon\,\operatorname{Re}
[N_RX_{n,i}-M_RX_{f,i}\cos\varphi],
\label{eq:appendix-quadratic-dc-current}
\end{equation}
where
\begin{equation}
\begin{aligned}
X_{n,i}&=h_R(\delta n_i^{R,(2)}-\delta n_i^{A,(2)})
-\delta n_i^{K,(2)},\\
X_{f,i}&=h_R(\delta f_i^{R,(2)}-\delta f_i^{A,(2)})
-\delta f_i^{K,(2)} .
\end{aligned}
\end{equation}
The integral extends over the real axis, with all coefficients
evaluated at $\epsilon$. The total response is
$\dot Q_0^{(2)}=\sum_{i=AA,A\Delta,\Delta\Delta}\dot Q_{0,i}^{(2)}$.
The current expressions include the powers of $\alpha$, as in
Eq.~\eqref{Thermal current}.

\end{document}